\documentclass[11pt,letterpaper]{article}
\usepackage[margin=1in]{geometry}
\usepackage{amsmath,amssymb,booktabs,graphicx}
\usepackage[hidelinks]{hyperref}
\hypersetup{pdftitle={When Does Phishing Return? Sharp Bounds After Domain Clearance},pdfauthor={Sayan Mondal}}
\newcommand{\ind}{\mathbf{1}}
\newcommand{\C}{\mathcal C}
\newcommand{\D}{\mathcal D}
\newcommand{\R}{\mathcal R}
\title{When Does Phishing Return?\\Sharp Bounds After Domain Clearance}
\author{Sayan Mondal\\[3pt]
\small Ph.D. Research Scholar\\
\small Department of Computer Science and Engineering\\
\small Indian Institute of Information Technology Guwahati\\
\small Guwahati, Assam 781015, India}
\date{}
\begin{document}
\maketitle
\begin{abstract}
A second phishing report can reflect uninterrupted activity, delayed reporting,
or a genuine return after clearance. Even with evidence of clearance,
an imprecise action date and gaps in monitoring can obscure the time of
recurrence. We study the first positive scheduled assessment after a
documented clean state in a fixed cohort of domains. We construct the exact
set of feasible return times for each domain and use finite selection
bounds to obtain sharp limits on recurrence within any time window.
We give a matching test for entire recurrence curves and extend the
window bounds to remediation batches with a common uncertain action date.
We analyze 1,542 timestamped captures from 20 series in a public
phishing measurement archive. Of eight series with a recorded HTTP 4xx
response, two show HTTP 200 in the next 12 hours. Sampling the nearest
capture at each scheduled hour retains this transition in only one series.
This comparison demonstrates a loss of information from sampling.
The archive does not establish clearance or renewed phishing content.
Separately, exhaustive checks agree with our construction on 7,938
synthetic histories. In a six-domain example, only 28 of 42 histograms
satisfying the cumulative bounds are jointly feasible.
\end{abstract}

\section{Introduction}
Suppose an incident log records successful cleanup on either Monday or
Tuesday. A Wednesday assessment confirms phishing. Did the domain return
within one day of cleanup? The answer depends on which date is correct.
For another domain the cleanup date may be certain but the first assessment
missing. In both cases a team reviewing the incident log faces the same
question. How many early returns must have occurred, and how many could
the record still accommodate?

The answer can affect a review of follow-up schedules. A team that checks
on days one and three might see a positive on day three after a negative
on day one. Assigning the first return to day three hides the possibility
that the day-two result would already have been positive. Assigning it
to day two as a precaution can overstate the evidence for early recurrence.
Reporting both limits makes the effect of the missing check explicit.

Three distinctions guide our analysis. First, removal from a feed is a
change in a reporting system. Clearance requires separate evidence that
the specified phishing condition ceased. Second, the unit followed here
is a domain under a fixed assessment protocol. A change of operator does
not erase a recurrence at that name, although it changes its interpretation.
Third, an episode between scheduled assessments can escape even a complete
record. We therefore define the outcome on the assessment grid itself.

We translate clearance evidence and incomplete assessments into sets
of possible first returns, preserving gaps in those sets. We then show
how to check whether a proposed timing distribution can be realized by
one assignment of events to domains. Finally, we analyze a batch of domains
whose clearance dates must agree. The mathematical tools are classical.
Our focus is the choice of evidence, the constraints it induces, and the
errors that arise when those constraints are discarded.

\section{Related work}
Moore and Clayton studied repeated compromise of hosts used for phishing
\cite{moore}. Their work establishes that repeat abuse is a longstanding
measurement problem. Bell and Komisarczuk examined three phishing blacklists,
including the reappearance of entries after removal \cite{bell}. A listing
history can answer a question about relisting directly. A cleanup
interpretation requires evidence about the underlying service during the gap.

Oest et al.\ combined multiple sources to study the timing of phishing
attacks and victim exposure \cite{oest}. Lee et al.\ examined site lifetimes
and changes after detection \cite{lee}. Detection provides a useful time
origin for measuring persistence. Our origin is a later clean state, so
a site continuously positive from detection onward cannot enter the cohort
on that evidence alone. This distinction also prevents a direct comparison
of our conditional recurrence fraction with an unconditional survival rate.

Turnbull's treatment of grouped and censored observations illustrates
likelihood-based inference from incomplete timing data \cite{turnbull}.
We ask a finite-cohort question before specifying a sampling or observation
model. The approach follows partial identification \cite{manski}. Once
each record gives a set of feasible times, the relevant inequalities are
finite versions of random selection bounds \cite{artstein}. Hall's marriage
theorem \cite{hall} supplies the integral feasibility argument. We include
the argument to specify which timing claims can be checked with individual
records.

\section{Evidence and target}
\subsection{An assessment that can be repeated}
Fix a cohort of $n>0$ distinct domain names, each with a verified prior
phishing incident and evidence of successful clearance. Use one index
action per name, selected by a rule fixed before inspecting follow-up.
For example, select the earliest qualifying action in a specified enrollment
period. Freeze the mapping from hostnames to domain names and the set of
resources assessed for each name. If a protocol covers only a fixed list of
paths, its conclusions concern that list. Extending them to every path at
the domain would require stronger evidence.

Let $t$ index scheduled assessments at a fixed daily time in UTC. Define
$X_{it}=1$ if the specified assessment would confirm phishing for domain
$i$ at $t$, and $X_{it}=0$ otherwise. This assumes a well-defined
binary outcome under a fixed vantage point and adjudication rule.
The recorded symbol $Y_{it}$ is $1$ or $0$ when that outcome is established
and $?$ when unresolved. A failed collection is unresolved. Missing entries
outside the retained archive are also coded $?$.
Sites that present different content to different visitors limit
the interpretation of either label.

\begin{table}[ht]
\centering\small
\caption{Evidence rules for a retrospective audit under a fixed assessment scope.}
\begin{tabular}{@{}p{.43\linewidth}p{.51\linewidth}@{}}
\toprule
Record & Permitted inference\\
\midrule
Dated remediation log with a validated clean assessment &
Candidate origin if the assessment is aligned to the grid.\\
Adjudicated archived phishing content & Positive at capture time.\\
Complete assessment meeting the clean rule & Negative at that assessment only.\\
Feed silence, lookup failure, or incomplete capture & Unknown outcome.\\
DNS change or certificate issuance alone & Context for review, insufficient to label content.\\
\bottomrule
\end{tabular}
\end{table}

\subsection{Uncertainty about clearance}
For each $i$, a separate incident record places the index clearance
at one of a finite set of grid times $\C_i$. The record guarantees
$X_{ic}=0$ at the actual origin $c$. Remove candidates with $Y_{ic}=1$.
A candidate with $Y_{ic}=?$ remains possible because selecting it forces
$X_{ic}=0$. Other candidate dates need not be clean. The index action need
not be the first negative assessment.

An empty candidate set signals a conflict. Such records require adjudication
and a separate count. Records without evidence that any clearance occurred
also fall outside this target. Converting a timestamp to a calendar date
does not establish a clean state at the scheduled check. If the only
evidence places an action between checks, use an independently verified
clean checkpoint as the origin and describe the resulting change of target.

For a positive integer horizon $H$, put $\D=\{1,\ldots,H,H+1\}$. The last
category means no positive assessment through $H$. Define
\begin{equation}
 T_i(c,X)=\min\bigl(\{j:1\le j\le H,\ X_{i,c+j}=1\}\cup\{H+1\}\bigr).
\end{equation}
For $B\subseteq\D$, the target count is $N(B)=\sum_i\ind\{T_i\in B\}$.
Dividing by $n$ gives a fraction of the enrolled cohort. The cumulative
fraction $F(h)$ uses $B=\{1,\ldots,h\}$. For $B=\{2,3\}$ a domain first
positive on day one contributes zero even if positive again on day three.

\paragraph{Completion model.}
Every retained candidate is possible. Given the true origin, all unresolved
outcomes except the forced clean state can take either value jointly.
Observed labels are correct. Initially, choices across domains may be
combined freely. These are restrictions on feasible records, with no
probability assigned to completions. Monitoring may fail more often during
an incident. If evidence imposes a minimum episode duration or a common
action date, unrestricted completion may admit impossible histories.
Section~\ref{sec:batch} treats the latter constraint.

\section{From records to bounds}
\subsection{The first positive can skip a date}
For candidate $c$ let $p_i(c)$ be the first recorded positive lag in
$1,\ldots,H$, or $H+1$ if there is none. Set
\begin{align}
 \R_i(c)&=\{j:1\le j<p_i(c),\ Y_{i,c+j}=?\}\cup\{p_i(c)\},\\
 \R_i&=\bigcup_{c\in\C_i}\R_i(c).
\end{align}

\paragraph{Proposition 1.}
The feasible values of $T_i$ are exactly $\R_i$.

\paragraph{Proof.}
Fix $c$. A positive recorded at $p_i(c)\le H$ prevents any later first
return. Every earlier recorded check is negative, so only an unresolved
check can produce an earlier return. Conversely, choose an unresolved
lag before $p_i(c)$, make all preceding unresolved lags negative, and
make the chosen lag positive. To realize $p_i(c)$ itself, make all
preceding unresolved lags negative. This also realizes the final category
when no positive is recorded. Each construction respects the clean origin.
Taking the union over allowed origins proves the claim. \hfill$\square$

For instance, the three post-clearance symbols $?,0,1$ allow days one
and three. Replacing this set by its interval hull introduces a spurious
day-two return. A direct implementation scans each candidate until the
first positive or the horizon. It uses $O(H\sum_i|\C_i|)$ time and $O(H)$
temporary space when processing one domain at a time.

\subsection{Counting returns within a window}
\paragraph{Proposition 2.}
Under unrestricted combination across domains, the sharp count limits are
\begin{equation}\label{eq:bounds}
 L(B)=\sum_i\ind\{\R_i\subseteq B\},\qquad
 U(B)=\sum_i\ind\{\R_i\cap B\ne\varnothing\}.
\end{equation}
Every integer between the limits is feasible.

\paragraph{Proof.}
Domains confined to $B$ must contribute. Domains disjoint from $B$ cannot
contribute. Each remaining domain has a witness on either side by
Proposition 1. Choose exactly the desired number of these domains to
contribute and combine their witnesses. \hfill$\square$

The width $U(B)-L(B)$ counts domains with evidence compatible with both
answers. A review team can list precisely which records can change
a particular count. For cumulative windows, choosing all earliest feasible
times attains the entire upper curve at once. Choosing all latest times
attains the lower curve. Interior curves require a further check.

\subsection{Which histograms describe possible cohorts?}
Let $m_t$ be proposed nonnegative integer counts summing to $n$ over
$t\in\D$, including the final category. Write $m(B)=\sum_{t\in B}m_t$.

\paragraph{Proposition 3 (finite selection criterion).}
A histogram is realizable if and only if
\begin{equation}\label{eq:hall}
 m(B)\le U(B)\quad\text{for every }B\subseteq\D.
\end{equation}

\paragraph{Proof.}
Necessity follows from Proposition 2. For sufficiency, create $m_t$ slots
of type $t$ and connect each slot to every domain allowing $t$. Any
subset of slots involving types $B$ has at most $m(B)$ members and
exactly $U(B)$ neighboring domains. Equation~\eqref{eq:hall} therefore
gives Hall's condition \cite{hall}. A matching covers all $n$ slots and
uses each domain once. Proposition 1 supplies a corresponding history
for each matched domain. \hfill$\square$

In practice create one node per domain and one per time category. Give
each domain one unit of supply, connect it to its feasible categories
with unit capacities, and give category $t$ a sink capacity $m_t$. An
integral flow of value $n$ certifies feasibility without enumerating
subsets. The lower inequalities follow by applying the upper inequalities
to complements. Checking prefixes alone loses constraints on where the
increments of a cumulative curve can occur.

\section{Shared clearance dates}\label{sec:batch}
One remediation ticket may cover several names. Suppose the log identifies
two possible dates for a batch action and confirms that every name was
cleared in the same action. Allowing each name to choose its own date
would ignore a piece of evidence.

Partition the domains into batches $g$. Let $A_g$ be the nonempty set of
dates allowed by the batch log and every member's record. Conditional on
one date $c\in A_g$, suppose completions within the batch combine freely.
Assume also that different batches can be completed separately. Define
$L_g(B,c)$ and $U_g(B,c)$ by applying \eqref{eq:bounds} to members of $g$
using $\R_i(c)$.

\paragraph{Proposition 4.}
The sharp lower and upper counts with shared dates are
\begin{equation}
 L_*(B)=\sum_g\min_{c\in A_g}L_g(B,c),\qquad
 U_*(B)=\sum_g\max_{c\in A_g}U_g(B,c).
\end{equation}
The exact set of counts is obtained by taking, for each batch, the union
of its conditional integer intervals and then adding one element from each
batch set in all possible ways.

\paragraph{Proof.}
For a fixed date, Proposition 2 gives all integers in the conditional
interval. Each admissible batch chooses exactly one date, giving the union.
Counts add across batches, and free combination permits any sum of
admissible batch counts. Choosing each batch minimum or maximum attains
the corresponding global endpoint. \hfill$\square$

\paragraph{A count known without knowing either outcome.}
Take $H=4$ and candidate dates 0 and 2. The two records, starting at
calendar day 0, are \texttt{0100000} and \texttt{0000010}. With origin 0
only the first name returns by day four. With origin 2 only the second
does. Thus the count is exactly one. Ignoring the shared date gives
bounds of zero and two. The positive on calendar day one in the first
record may precede the index action, which is why that record is compatible
with either origin.

If both names instead have the first record, the possible counts are
zero and two with a gap at one. Even the sharp endpoints can therefore
conceal an impossible intermediate count. For an entire histogram, one
can fix one date per batch and apply Proposition 3, accepting if any such
date vector succeeds. This exact procedure can require exponentially
many date vectors. The simpler endpoint calculation avoids that cost
when only one window is of interest.

\section{Results}
\subsection{A case study with archived phishing-site measurements}
\label{sec:archive}
We use the public sample accompanying the study by Lee et al.\
\cite{lee,archive} to examine what happens when irregular observations
are reduced to scheduled checks. This analysis measures a change in HTTP
status. The records used here lack independent evidence of remediation,
so we cannot enroll them in the clearance cohort defined in Section~3.
We use the same mathematics with a different binary outcome and origin.

\paragraph{Sample construction.}
We read the first 128 MiB of the compressed Zenodo archive in storage
order, grouping timestamped directories by their top-level folder.
We discarded the final folder because the byte limit could truncate it.
The remaining 20 series contain 1,542 capture times. We retained elapsed
minutes and numeric status codes, replacing folder names with sequential
identifiers. The first 128 MiB form a convenience sample. Archive order,
the size of each capture and the duration of observation can affect inclusion.
Distinct folders may refer to related resources.

The sample contains 1,215 responses with code 200, 276 with code 304,
nine each with codes 403 and 404, and six with code 451. The remaining
27 captures have no usable status. We selected the eight series containing
at least one 4xx response and measured time from the first such response
in each series. A 4xx code alone cannot establish that an operator cleaned
a site. Likewise, a 200 response does not identify the page content.

\begin{figure}[htbp]
\centering
\includegraphics[width=.96\linewidth]{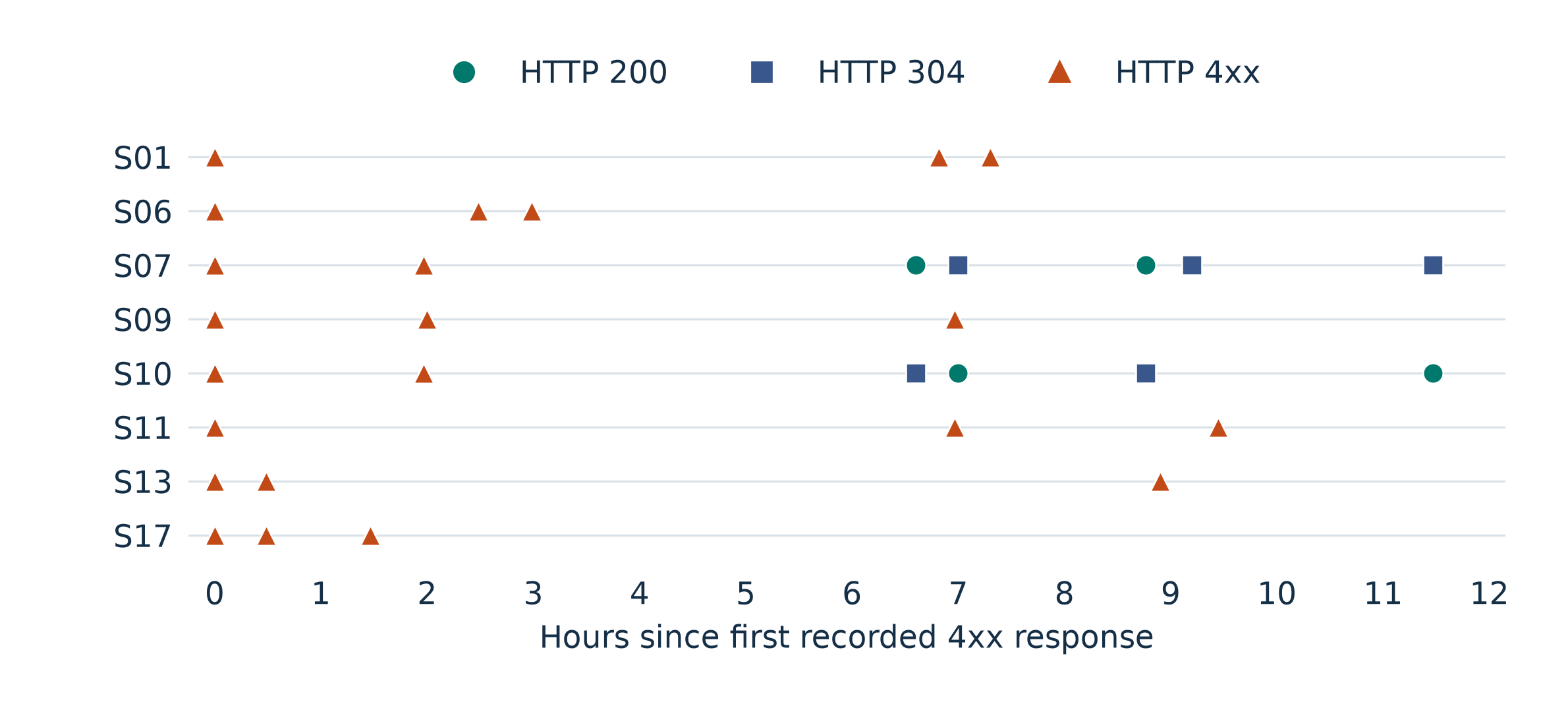}
\caption{Recorded responses through 12 hours after the first 4xx in each
eligible series. Points mark actual capture times. A blank stretch has no
plotted response. Both S07 and S10 recorded HTTP 200 after HTTP 451.
Data adapted from Lim et al.~\cite{archive}.}
\label{fig:captures}
\end{figure}

\paragraph{What the archive shows.}
Two of the eight series recorded a 200 response within 12 hours
(Figure~\ref{fig:captures}). The first such observations were at 396
minutes in S07 and 420 minutes in S10. In the other six series the
last recorded follow-up occurred before the end of the window. The
observed count of two therefore describes the available captures.
It cannot resolve what happened during unobserved periods.

\paragraph{Hourly sampling rule.}
For hours $j=1,\ldots,12$, we selected the capture closest to minute
$60j$ in the interval $(60j-30,60j+30]$, breaking ties toward the earlier
capture. We coded HTTP 200 as one, other recorded status codes as zero,
and absent or unusable observations as unknown. In particular, 304 counts
as zero for this exact-code outcome. It carries no negative judgment
about phishing content. We use the selected capture as the assessment for
its slot without assuming that its status persisted for the entire hour.

\begin{figure}[htbp]
\centering
\includegraphics[width=.96\linewidth]{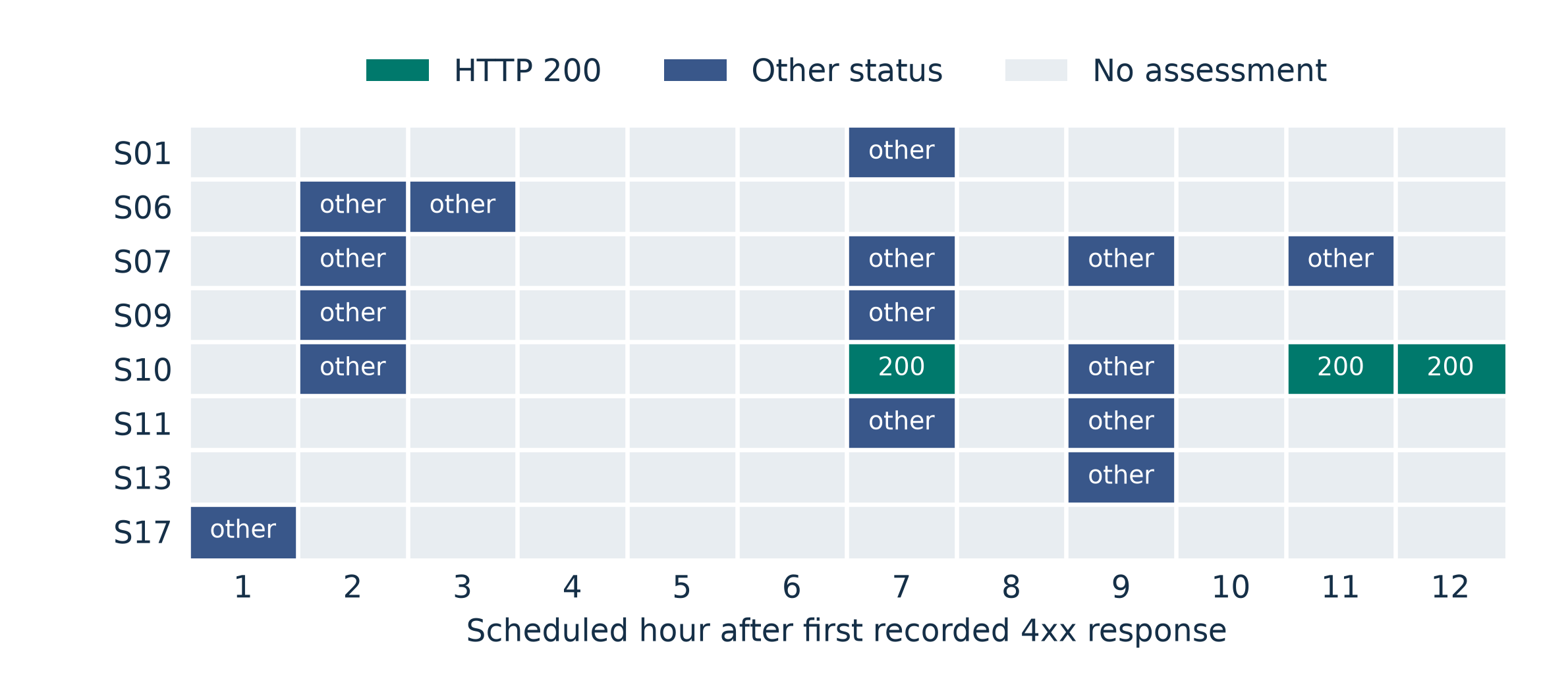}
\caption{The same eight series after hourly selection. Of 96 slots,
18 have an assessment. Three selected 200 responses all belong to S10.
Blank cells remain unresolved in the bounds. Source data from
Lim et al.~\cite{archive}.}
\label{fig:grid}
\end{figure}

\paragraph{Effect on observed transitions.}
The hourly rule retains a 200 response in only one series
(Figure~\ref{fig:grid}). In S07 the 200 at minute 396 competes with a
304 exactly at minute 420. The latter is selected for hour seven.
Similarly, the 200 at minute 526 is 14 minutes from hour nine, whereas
the 304 at minute 552 is 12 minutes away. The hourly record therefore
omits both 200 responses even though they remain visible in the archive.
This example separates two sources of information loss. A slot may have
no capture, or a selection rule may discard a capture within a populated
slot.

\paragraph{Bounds and sensitivity.}
Of 96 hourly slots, three contain HTTP 200, 15 contain another code
and 78 are unresolved. Applying \eqref{eq:bounds} to the hourly outcome
gives a first-hour count between zero and seven. The upper limit reaches
eight at hour two. The lower limit reaches one at hour seven and remains
there through hour twelve. The final bounds of one to eight cover the
completed hourly assessments only. They do not bound the count of series
with a 200 anywhere in the raw archive, for which two witnesses already
exist.

Narrowing the selection interval to $(60j-15,60j+15]$ reduces the number
of populated slots from 18 to 12. Only one selected 200 remains, again
in S10. The 12-hour bounds remain one to eight despite the loss of six
assessments. In this sample, the number of populated slots alone does
not describe how much information they provide about the first event.

\subsection*{Synthetic evaluation}
The following experiments isolate assumptions that the HTTP records cannot
verify. They use constructed histories with a known clean state and a
phishing-specific outcome. Their counts are separate from the archive study.

\subsection{Recurrence in a six-domain synthetic cohort}
Table~\ref{tab:records} gives an artificial cohort with freely combinable
origins. Each string starts at calendar day 0. The prior verified incident
is assumed to precede the displayed record. The horizon is four days, so
category 5 denotes no return observed in the completed four-day window.

\begin{table}[ht]
\centering
\caption{Synthetic assessments and feasible first-return categories.
A question mark is an unresolved check.}
\label{tab:records}
\begin{tabular}{@{}cccc@{}}
\toprule
Domain & Days 0--5 & Allowed origins & Feasible categories\\
\midrule
A & \texttt{00100?} & $\{0,1\}$ & $\{1,2\}$\\
B & \texttt{0?0100} & $\{0\}$ & $\{1,3\}$\\
C & \texttt{000000} & $\{0,1\}$ & $\{5\}$\\
D & \texttt{0000?0} & $\{0,1\}$ & $\{3,4,5\}$\\
E & \texttt{010000} & $\{0\}$ & $\{1\}$\\
F & \texttt{0?0001} & $\{0,1\}$ & $\{1,4,5\}$\\
\bottomrule
\end{tabular}
\end{table}

For F, origin 0 places the final positive outside the window. The missing
check on day one determines whether the category is 1 or 5. Origin 1
forces that check clean and brings the final positive into the window
at lag four. This produces three feasible outcomes from a record with
one unresolved check.

\begin{table}[ht]
\centering
\caption{Sharp counts for the six records. The last column lists the
domains whose membership in the specified window can change.}
\label{tab:windows}
\begin{tabular}{@{}lcccl@{}}
\toprule
First return & Lower & Upper & Width & Unresolved membership\\
\midrule
Day 1 & 1 & 4 & 3 & A, B, F\\
By day 2 & 2 & 4 & 2 & B, F\\
By day 3 & 3 & 5 & 2 & D, F\\
By day 4 & 3 & 5 & 2 & D, F\\
Days 2--3 & 0 & 3 & 3 & A, B, D\\
\bottomrule
\end{tabular}
\end{table}

By day four, A, B and E must have returned, C cannot have returned,
and D and F remain unresolved. Thus $F(4)$ lies between $3/6$ and $5/6$.
An audit focused on that horizon gains nothing from resolving B's first
check. The same check matters for a one-day review. The choice of window
therefore changes which archived records warrant further adjudication.

\subsection{Joint feasibility of recurrence curves}
The proposed histogram $(1,2,0,0,3)$ has cumulative counts $(1,3,3,3)$
through day four. Each fits Table~\ref{tab:windows}. Yet only A can first
return on day two. Taking $B=\{2\}$ in \eqref{eq:hall} rules out the
histogram. Among the $\binom{10}{4}=210$ ways of allocating six names
to five ordered categories, 42 satisfy every cumulative bound. Direct
enumeration of assignments yields 28 distinct feasible histograms.
Testing all 32 subsets of categories accepts precisely those same 28.
The cumulative check therefore admits 14 impossible histograms among
its 42 accepted candidates, exactly one third. This fraction describes
the enumeration of distinct histograms for this cohort. It gives no
probability of error for a fitted model or a different cohort.

\subsection{Sensitivity to the timing of a missing assessment}
We held the clearance date fixed at day zero and removed one of four
scheduled follow-up assessments. For each position of the gap, we
enumerated all eight binary assignments to the other three days.
For each resulting record, we evaluated two questions. Can we determine
the first-return category exactly? Can we determine whether a return
occurred by day four? A record has ambiguous timing if $|\R_i|>1$.
Its day-four status is ambiguous if $\R_i$ contains both category 5
and at least one earlier category.

\begin{table}[ht]
\centering
\caption{Effect of one missing assessment. Each row covers eight distinct
synthetic records with the same gap position.}
\label{tab:gap}
\begin{tabular}{@{}lrrr@{}}
\toprule
Missing check & Records & Ambiguous timing & Ambiguous day-four status\\
\midrule
Day 1 & 8 & 8 & 1\\
Day 2 & 8 & 4 & 1\\
Day 3 & 8 & 2 & 1\\
Day 4 & 8 & 1 & 1\\
\bottomrule
\end{tabular}
\end{table}

With day one missing, every record admits more than one first-return
category. With day four missing, only one does
(Table~\ref{tab:gap}). The reason is that an earlier recorded positive
fixes the first return before the gap. For a gap on day $d$, all $d-1$
earlier checks must be negative for the gap to matter. The remaining
$4-d$ checks can take any values, giving $2^{4-d}$ ambiguous records.

By contrast, a single observed positive anywhere resolves the day-four
question. Only the all-negative sequence of observed checks leaves it
open, regardless of which day is missing. For example, the record
\texttt{?001} guarantees a return by day four but permits first returns
on days one and four. Recovering the missing assessment would settle the
timing without changing the four-day count. The enumeration gives each
observed pattern equal weight for comparison. Actual monitoring records
may have a different distribution of patterns.

\subsection{Exhaustive verification on small inputs}
We checked the scan against a separate procedure that fills every
question mark with each possible binary value and reads the first
positive directly. The test enumerates all seven-symbol strings over
$\{0,1,?\}$ and every nonempty subset of admissible origins among
days 0, 1 and 2. A positive at a candidate excludes that origin.
For an unresolved origin the brute-force outcome at the origin itself
can be fixed to zero without affecting any subsequent lag.

For each of the first three positions there are three ways to leave
it unselected and two ways to select it. Excluding the empty choice
and allowing all four trailing symbols gives
\[
 (5^3-3^3)3^4=7{,}938
\]
record--candidate pairs. For every pair, the sets from the scan and
binary completion agreed. For each of the ten nonempty contiguous
windows in days one through four we also compared the two indicator
bounds with the minimum and maximum membership across feasible
outcomes. All 79,380 comparisons agreed. The histogram check above
tests joint feasibility separately. The two-domain batch calculation
checks both possible common dates. These finite tests check implementation
behavior on small examples. The proofs provide the general argument.

\section{Using the bounds in a retrospective study}
\paragraph{Enrollment and exclusions.}
Start with an authorized archive of incident and remediation records.
Specify the enrollment dates, assessment schedule, domain mapping, evidence
rules, and windows before inspecting outcomes. Record how many names
lack confirmed clearance, have contradictory evidence, or share a ticket.
Keep names with incomplete follow-up in the denominator. If late entrants
have little observable follow-up, report their widths separately. Removing
them silently changes the cohort.

\paragraph{Evidence review.}
Record capture time separately from report time. Preserve a reason code
for each unknown, including archive truncation, collection failure and
conflicting labels. Have reviewers adjudicate disagreements using the
same scope as the original clean assessment. If an observed label is
doubtful, repeat the calculation with that label unresolved while
retaining any independently established clearance constraint. Enlarging
the set of feasible histories can only weakly lower the minimum and
weakly raise the maximum for a fixed cohort.

\paragraph{Decision rule.}
For a review threshold $q$, a claim that more than a fraction $q$ returned
is compelled when $L(B)>nq$ and refuted when $U(B)\le nq$. Otherwise the
records leave the claim open. In the six-name example, a strict majority
by day four remains unresolved because exactly three returns are possible.
A review that reports only the five possible returns would miss that case.

\paragraph{Interpretation and limitations.}
The bounds describe a fixed cohort. They are not confidence intervals,
and enlarging the cohort need not narrow them. A fully unobserved
follow-up permits every return time and the final category. A feed
containing positives alone may therefore offer little information about
the upper bound. Errors in confirmed labels, missing candidate dates,
or an incorrect assumption that tickets can be separated may invalidate
even a narrow interval.

A domain can change hands or host many unrelated tenants. A return at
the same name does not identify a repeat offender, a failed repair, or
the same campaign. Comparing two providers can also confound enrollment
criteria, monitoring intensity and incident mix. No counterfactual
outcome under a different remediation policy is identified here.
An empirical study would need to establish how often its archives
actually support the clean-state and shared-date assumptions.

\section{Conclusion}
The archive analysis shows how a choice made during data preparation
changes the evidence for a return. Two series recorded HTTP 200 after a
4xx response within 12 hours, but the hourly rule retained this event
in only one. Preserving all timestamps alongside a scheduled summary
allows an auditor to distinguish discarded observations from absent ones.
Neither HTTP status establishes a change in phishing content.

With independent clearance evidence, an archive can establish whether phishing returned within a specified
window even when it cannot establish the first day of return. In the
six-domain example, three domains certainly returned by day four and
two more could have returned. Only the records for D and F could change
that count. A team reviewing a claim of majority recurrence could therefore
focus its review on those two records.

The distinction between timing and occurrence also matters for designing
follow-up. Across the 32 single-gap records, a missing first check left
the timing ambiguous in all eight patterns for that position. A missing
last check did so in only one. Each gap position left exactly one pattern
with uncertain day-four status. An archive intended to support time-to-return
analysis should preserve early assessments even when a later positive
has already established recurrence.

Two further checks matter when reporting aggregate results. Enforcing
domain-level feasibility ruled out 14 of the 42 histograms that passed
the cumulative checks. Enforcing a shared clearance date in the two-domain
example narrowed the count from zero through two to exactly one. These
examples show why an audit should preserve both the individual assessment
histories and the links between records covered by a common action.

The results establish what follows from the stated evidence assumptions
on synthetic inputs. Estimating recurrence in practice requires a cohort
with independently documented clearance. A field study could first measure
how often the archive supports that requirement, then report how much the
bounds narrow when reviewers recover missing checks or resolve batch dates.
That comparison would show which records most improve the estimates for
each reporting window.

\section*{Data, ethics and reproducibility}
The supplementary files include de-identified elapsed times and status
codes derived from the Zenodo sample \cite{archive} under
\href{https://creativecommons.org/licenses/by/4.0/}{CC BY 4.0}.
We removed resource identifiers and absolute timestamps. No live phishing
sites were contacted. The remaining experiments use synthetic records.
Run \texttt{figures.py} beside \texttt{observations.csv} and
\texttt{check.py} with Python and Matplotlib to reproduce the figures
and hourly bounds. Run \texttt{check.py} to verify the synthetic results.

\end{document}